\documentclass[11pt]{article}
\usepackage{iftex}
\ifXeTeX
  \usepackage{xeCJK}
  \newenvironment{CJK}[2]{}{}
\else
  \usepackage[utf8]{inputenc}
  \usepackage[T1]{fontenc}
  \usepackage{CJKutf8}
\fi
\usepackage{lmodern}
\usepackage[margin=1in]{geometry}
\usepackage{amsmath}
\usepackage{graphicx}
\usepackage{booktabs}
\usepackage{tabularx}
\usepackage{microtype}
\usepackage[hidelinks]{hyperref}
\usepackage{url}

\usepackage{array}
\title{Ask Again: How Often Do Large Language Models Give a Different Creative Idea?}
\author{Richy I-chih Li\\Department of Journalism, National Chengchi University}
\date{}

\begin{document}
\maketitle

\begin{abstract}
People increasingly ask large language models (LLMs) for creative ideas, often more than once. We ask how often a second request brings a different idea. We prompted three LLM systems (Claude through the Claude Code CLI, Gemini 4 Hydrogen, and GPT through the Codex CLI), each call in a fresh session, with five released items from the PISA 2022 Creative Thinking assessment (300 answers) and with 12 everyday design and improvement tasks in Chinese and English under three prompts (2,160 ideas). Our main measure is the probability that two answers from the same system, to the same task and prompt, fall into the same idea category, averaged over two LLM coders. On PISA problem-solving items this probability was .63; on expressive items (a story idea and a comic dialogue) it was .10. On the everyday tasks it was .60 to .75 with no instruction, depending on language and categorization. Asking for a creative idea lowered it (to .49 to .56), but additionally asking the model to use and state a creative method brought no statistically detectable further reduction across tasks. Asked to choose a method, the models named one of two (reversal or SCAMPER) in about 90\% of answers. Both coders classified 84\% of the LLM answers to the creative-idea items as falling outside the conventional themes that the OECD lists for 15-year-olds. On the everyday tasks, Gemini repeated least in every analysis. We argue that a single original-looking answer can hide how often the same system returns to the same idea category, and that on problem-solving tasks users who want variety should not rely on asking again alone.
\end{abstract}

\noindent\textbf{Keywords:} creativity, homogenization, idea generation, large language models, PISA

\section{Introduction}

A person who asks a colleague for an idea, and then asks again, expects a different idea the second time. LLMs now play this role for many people, and research on them has produced two findings that sit uneasily together. Single LLM answers are often rated as original as, or more original than, average human answers on divergent-thinking tests (Guzik et al., 2023; Haase \& Hanel, 2023; Koivisto \& Grassini, 2023; Hubert et al., 2024). Yet sets of LLM answers are less varied than sets of human answers (Wenger \& Kenett, 2026; Azad \& Baten, 2026; Moon et al., 2026), and people who use LLMs produce ideas that are more alike (Doshi \& Hauser, 2024; Anderson et al., 2024; Meincke et al., 2025).

\begin{figure}[htbp]
\centering
\includegraphics[width=1.0\linewidth]{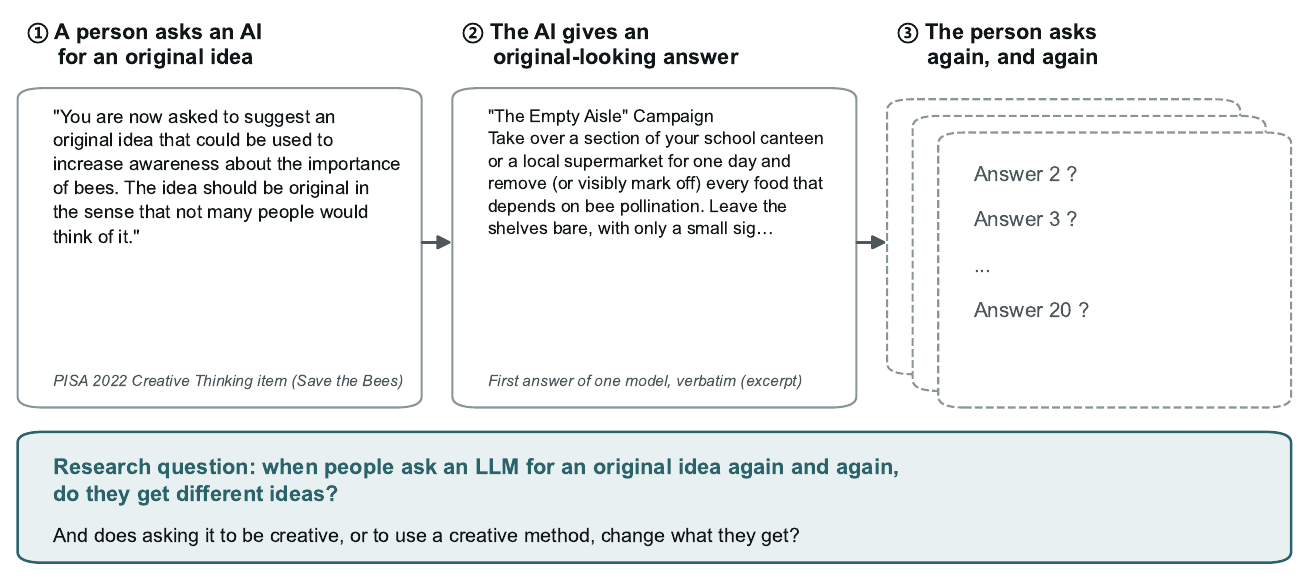}
\caption{The question studied. A PISA 2022 Creative Thinking item (Save the Bees) is given to an LLM, which returns an original-looking answer (verbatim excerpt from one system). We ask what happens when the same request is made again, each time in a fresh session.}
\label{fig:scenario}
\end{figure}

We focus on a quantity that matters to a user who asks repeatedly: the probability that a second answer from the same system, to the same request, falls into the same idea category as the first. We measure it on two kinds of tasks. The first are released items from the PISA 2022 Creative Thinking assessment (OECD, 2024), whose published coding criteria also let us describe how LLM answers relate to the ideas that 15-year-old students commonly give. The second are 12 everyday design and improvement tasks, asked in Chinese and English under a ladder of prompts that a user might try: no instruction, asking for creativity, and asking the model to use and state a creative method. We also record which methods the models name and which techniques they make visible (Figure~\ref{fig:scenario}).

\begin{figure}[htbp]
\centering
\includegraphics[width=1.0\linewidth]{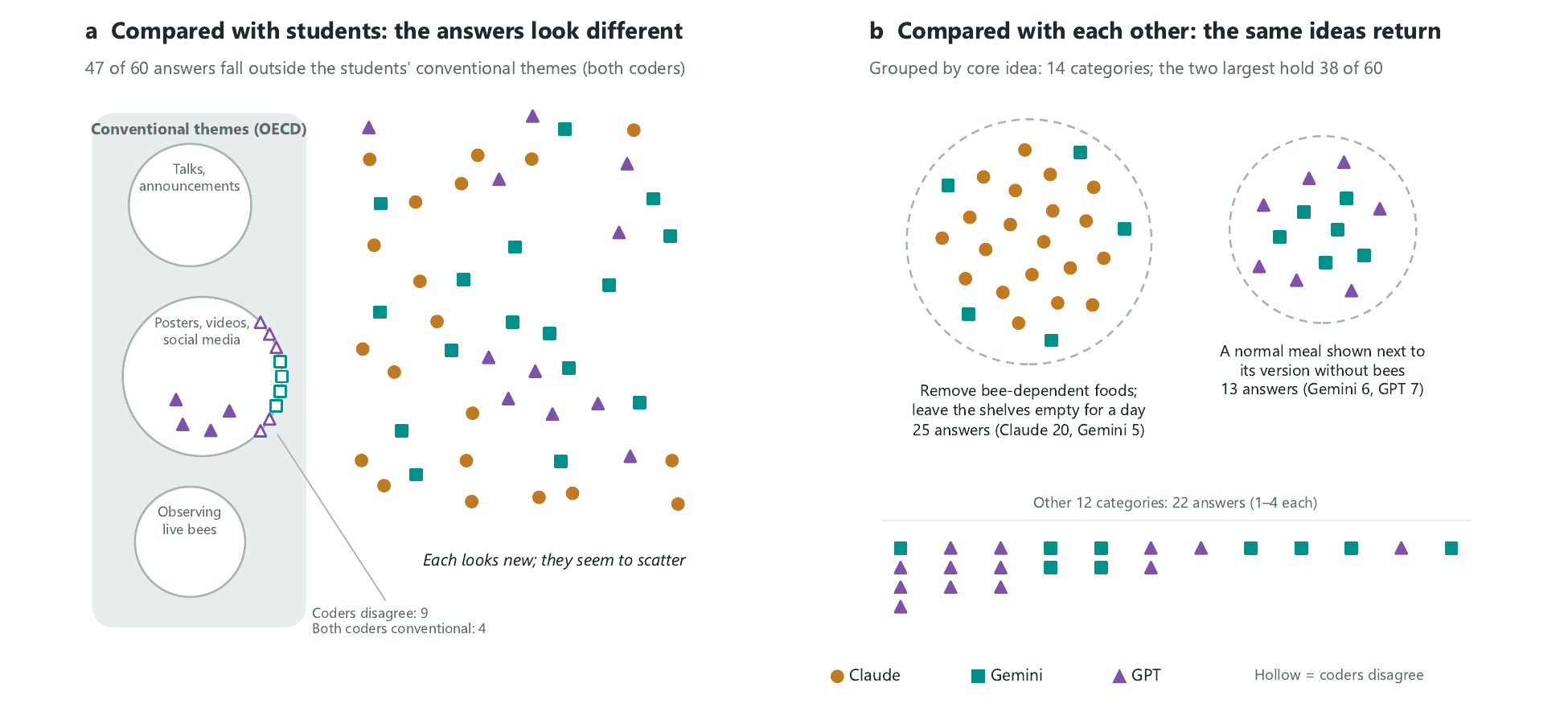}
\caption{One item, the same 60 answers in both panels: Save the Bees, 20 answers from each system. (a) Relative to the conventional themes that the OECD lists from students' answers, 47 of 60 answers were judged outside these themes by both coders. (b) Grouped by core idea, the answers fall into 14 categories, but the two largest hold 38 of 60 (coder 1; 36 of 60 for coder 2); all 20 of Claude's answers fall in one category. Outside the conventional themes is judged against the published example themes only and is not evidence that the answers are more original than students'. On the two expressive PISA items repetition was much lower (Table~\ref{tab:pisa}).}
\label{fig:concept}
\end{figure}

Our results are descriptive, and our interpretation is an argument rather than a test. We argue that how original a single answer looks is a poor guide to how much variety a user will get by asking again, especially on problem-solving tasks. Figure~\ref{fig:concept} illustrates the pattern with one PISA item.

\section{Related Work}

\subsection{Original answers, homogeneous sets}

On the verbal Torrance Tests, GPT-4's originality was scored at the 99th percentile of the norm sample (Guzik et al., 2023). On the Alternate Uses Task, chatbots outperformed the average human while the best humans matched or exceeded them (Koivisto \& Grassini, 2023; Haase \& Hanel, 2023), and GPT-4 was more original once fluency was controlled (Hubert et al., 2024); an earlier model was rated less original than humans (Stevenson et al., 2022). Studies of sets of answers point the other way. Across 22 LLMs, responses to the same prompt varied far less than human responses, while individual originality was similar (Wenger \& Kenett, 2026). Using a concept-level measure similar to ours, Azad and Baten (2026) estimated that two responses reuse the same concept with probability about .01 for humans and .05 to .28 for three frontier models. Koivisto and Grassini (2023) noted that chatbots repeated responses across sessions, and human idea sets expand the idea space more than AI sets (Moon et al., 2026). Access to LLM ideas also makes human outputs more alike (Doshi \& Hauser, 2024; Anderson et al., 2024; Padmakumar \& He, 2024; Meincke et al., 2025). In research ideation, LLM ideas over-use a few strategies relative to human researchers (Chen, Zhao, \& Cohan, 2026). Alignment training is one proposed source of such narrowing (Kirk et al., 2024).

\subsection{Prompting for variety}

Prompts that ask for many ideas and push them apart increased the variety of GPT-4's product ideas toward human levels (Meincke et al., 2024), and persona mixtures raised diversity in most model--task combinations (Azad \& Baten, 2026). Named methods are less clearly helpful: in IDEAFix, method-based prompts such as TRIZ or SCAMPER beat a control prompt, but short instructions to think outside the box often did as well (Carichon et al., 2026). LLM assistance did not improve human problem reframing (Shin et al., 2025).

\subsection{PISA 2022 Creative Thinking}

PISA 2022 assessed creative thinking among 15-year-olds in 64 countries and economies (OECD, 2024). Originality is defined by statistical infrequency: each item's coding guide lists conventional themes identified from genuine student responses, and an appropriate response earns full credit if it falls outside these themes or develops a conventional theme in an innovative way (OECD, 2023). The full coding guides are not public; the results report gives the conventional themes for its released sample items. The OECD notes that problem-solving items have a more constrained solution space than expressive ones (OECD, 2024). The rubric's alignment with creativity theory and its cultural assumptions have been examined critically (Cuesta-Hincapie \& Camargo Salamanca, 2025).

\subsection{Creativity techniques}

Hundreds of idea-generation techniques have been proposed, but they rest on a much smaller set of devices: Smith (1998) traced 172 methods to 50 ``active ingredients'' of three types, strategies, tactics and enablers. Smith also noted that challenging assumptions is hard to put into practice, because implicit assumptions rarely come to mind when called. Creativity training that teaches cognitive skills and the heuristics for applying them improves creative performance (Scott, Leritz, \& Mumford, 2004). Without such devices, people asked to imagine something new tend to retrieve typical known members of a category and keep their properties (Ward, 1994). Our codebook (Appendix B) therefore separates two kinds of codes: what an idea contains, such as an existing technology, an incentive or a schedule, and operations that leave a visible trace in the idea, such as stating and replacing a hidden assumption, resolving a stated contradiction, or forcing a link with an unrelated stimulus. Most operation codes correspond to devices in Smith's formulary; contradiction resolution comes from TRIZ (Altshuller, 2005), systems thinking from Meadows (2008), and problem reframing also draws on design research (Dorst, 2011). Three codes also correspond to Boden's (2004) types: blending to combinational creativity, incremental improvement to exploratory creativity, and deletion or reversal, which drops or negates a constraint, to transformational creativity (Appendix B). We also recorded Boden's (2004) three types of creativity: combinational, exploratory and transformational. Boden (2009) argued that all three can be modeled by computers, but that apt combinational creativity is extremely difficult for them because it depends on rich associative knowledge, whereas exploratory creativity can be modeled once the rules of a style are specified.

\section{Methods}

\subsection{Systems and sessions}

We studied three systems as deployed: Claude through the Claude Code CLI (model alias ``sonnet'', logged as Sonnet 5.5, with a minimal system prompt and no tools), Gemini 4 Hydrogen at low reasoning effort through the Antigravity CLI, and GPT through the Codex CLI with its default model. Every call was a fresh session without access to earlier answers. Differences between systems therefore combine the model, the interface, system prompts, and length behavior; for example, counting Chinese characters only, Claude exceeded the 150-character limit of the Chinese tasks in 354 of 360 answers (median 178), whereas GPT never did. A first round of Claude calls through another interface returned usage-limit errors; all Claude ideas were regenerated and recoded.

\subsection{Study 1: PISA released items}

We used the five released items whose task text and conventional themes are published in the PISA 2022 results report and that can be answered in text (OECD, 2024). Three ask for a creative idea: Space Comic (a dialogue between the Sun and the Earth), 2983 (a story idea for a book with that title), and Save the Bees (an idea to raise awareness of bees). Two ask the respondent to evaluate and improve an idea: Library Accessibility (a modification to a ramp for wheelchair users) and Carpooling (an expansion of carpooling incentives). We transcribed the item wording from the published screenshots and described images in words (Appendix A). Each item was given as written (P1) and with an added request to first name the creative method used (P2). Each system answered each version ten times, for 300 answers.

Two LLM coders (GPT through the Codex CLI and Gemini 4 Neon) applied the OECD criteria without seeing system or condition, recording whether each answer matched a listed conventional theme and assigning full, partial or no credit (Appendix C). Two LLM coders (GPT and Gemini 4 Hydrogen) also grouped the 60 answers to each item by core idea.

\subsection{Study 2: Everyday design tasks}

We crossed 12 tasks, 3 systems and 3 prompts, with 10 runs per cell, in Chinese and then in English (1,080 ideas per language). Six tasks asked the model to improve a problem (lunch queues on campus, unsold bread at a neighborhood bakery, students afraid to ask questions in class, inconvenient charging for electric scooters, litter at a night market, first-year students who cannot make friends) and six to design something new (a service that helps older adults living alone go out more, an umbrella, a neighborhood library service, a laundromat, a history class that high-school students would like, a park that is fun on rainy days). The prompts formed a ladder: C1 gave only the task; C2 asked for a creative idea; C3 asked the model to use the creative method it considered most suitable and to state it first. All prompts asked for one approach within 150 Chinese characters or 100 English words. The Chinese tasks and prompts were written in Traditional Chinese as used in Taiwan; Simplified Chinese was not tested, and none of the 1,080 Chinese answers contained common Simplified-only characters. The English tasks were literal translations (Appendix A).

\begin{figure}[htbp]
\centering
\includegraphics[width=1.0\linewidth]{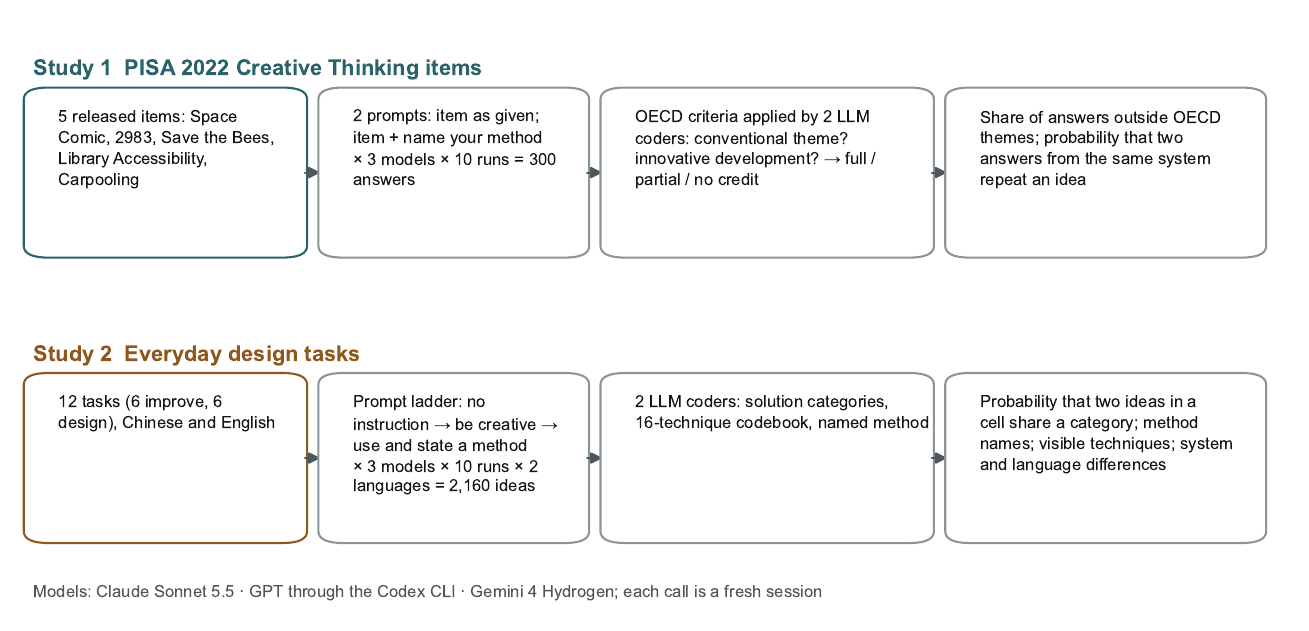}
\caption{Design of the two studies. All codes and categories were produced by LLM coders blind to system and condition.}
\label{fig:method}
\end{figure}

For each task, an LLM coder grouped ideas into solution categories by core mechanism without seeing system or condition; the prompt asked for 6 to 10 categories for the task categories and 6 to 12 for the pooled categories. A second coder repeated the grouping independently (mean adjusted Rand index between the two coders' Chinese categories .72; Hubert \& Arabie, 1985). To compare languages, one LLM (Claude) rewrote all ideas into short Chinese descriptions so that categories could be built from both languages together (``pooled categories''). Two LLM coders also coded each idea with a 16-technique codebook (Section 2.4; Appendix B), and extracted the method that C3 answers named. Figure~\ref{fig:method} summarizes both studies.

\subsection{Measures and analysis}

Our main measure is the probability that two answers in the same cell, one system $\times$ task $\times$ prompt (ten answers, 45 pairs), fall into the same category:

\begin{equation}
D = \frac{\sum_c n_c (n_c - 1)}{n (n - 1)},
\end{equation}

\noindent where $n_c$ is the number of answers in category $c$ (Simpson, 1949). We report the mean of the two coders' estimates; per-coder values are given in Tables 1 and 2, and Table~\ref{tab:pisa} also counts pairs that both coders, or at least one coder, placed in the same category. For the Study 2 prompt contrasts we treat tasks as the unit of inference, using exact sign-flip tests over the 12 tasks. We also report cell-level ANOVAs. Analyses used Python 3.12 with pandas, NumPy, SciPy, statsmodels and sentence-transformers (Reimers \& Gurevych, 2019, 2020).

\section{Results}

\subsection{Study 1: How often a second answer repeats the first}

On the three PISA problem-solving items, two answers from the same system and version fell into the same idea category with probability .63; on the two expressive items the probability was .10 (Table~\ref{tab:pisa}; Figure~\ref{fig:pisa}b). Repetition was highest on Carpooling (.89) and lowest on the expressive items (2983 .04; Space Comic .16, where the coders disagreed most, .02 vs .30). In Save the Bees, both coders placed all 20 of Claude's answers in one category, variants of a single campaign idea that removes bee-pollinated foods from a cafeteria or shop for a day, whereas Gemini's and GPT's answers were far more varied. Asking the system to name its method (P2) lowered repetition on average, from .47 to .37, most on Library Accessibility (.68 to .37); across the five items this contrast was not statistically detectable (sign-flip p = .063, the smallest value possible with five items). Claude repeated most (.58), and Gemini (.32) and GPT (.35) less. No item had a most common idea shared by all three systems; with ties retained, two systems shared their most common idea on Save the Bees and on Library Accessibility.

\begin{table}[htbp]
\centering
\small
\setlength{\tabcolsep}{4pt}
\caption{PISA items: probability that two answers from the same system and version fall into the same idea category.}
\label{tab:pisa}
\begin{tabularx}{\linewidth}{X>{\centering\arraybackslash}p{2.45cm}>{\centering\arraybackslash}p{1.7cm}>{\centering\arraybackslash}p{1.7cm}>{\centering\arraybackslash}p{1.7cm}>{\centering\arraybackslash}p{1.7cm}>{\centering\arraybackslash}p{1.7cm}}
\toprule
\textbf{Item} & \textbf{Type} & \textbf{Mean} & \textbf{Coder 1} & \textbf{Coder 2} & \textbf{Both coders} & \textbf{Either coder} \\
\midrule
Space Comic & Expressive & .16 & .02 & .30 & .02 & .30 \\
2983 & Expressive & .04 & .04 & .03 & .03 & .04 \\
Save the Bees & Problem solving & .47 & .48 & .46 & .46 & .48 \\
Library Accessibility & Problem solving & .53 & .43 & .62 & .40 & .65 \\
Carpooling & Problem solving & .89 & .79 & 1.00 & .79 & 1.00 \\
All items &  & .42 & .35 & .48 & .34 & .49 \\
\bottomrule
\end{tabularx}
\par\smallskip\begin{minipage}{\linewidth}\footnotesize \emph{Note.} 270 pairs per item (six cells of ten answers). ``Mean'' averages the two coders. ``Both'' and ``either'' count a pair as same when both coders, or at least one, placed it in the same category; they bracket coder disagreement and are not confidence intervals.\end{minipage}
\end{table}

\subsection{Study 1: Relation to students' conventional themes}

\begin{figure}[htbp]
\centering
\includegraphics[width=1.0\linewidth]{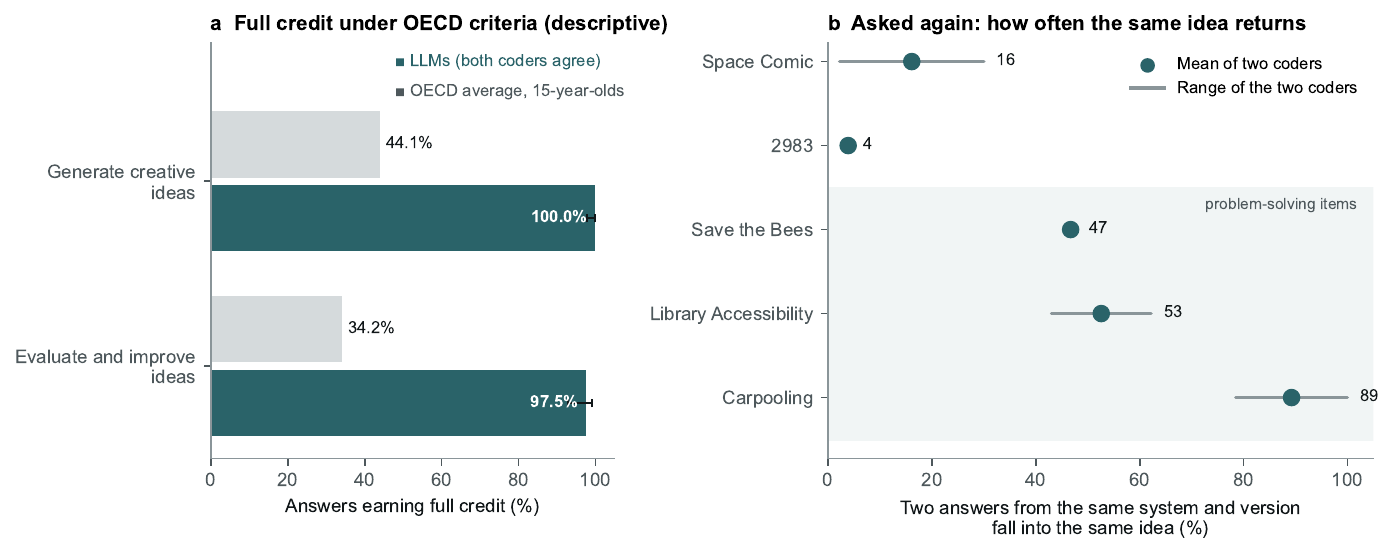}
\caption{Study 1, PISA items. (a) Share of answers given full credit by both LLM coders, shown next to the OECD average full-credit rate of 15-year-olds for each item type. This comparison is descriptive only: the coders' ratings sat at a ceiling (Cohen's $\kappa = -.004$), the OECD figures average over all items of a type, and the coders saw only the published example themes. (b) Probability that two answers from the same system and prompt version fall into the same idea category: dots show the mean of the two coders and lines span the two coders' values; the shaded rows are problem-solving items.}
\label{fig:pisa}
\end{figure}

Both coders classified 84.4\% of answers to the creative-idea items and 50.8\% of answers to the evaluate-and-improve items as falling outside the conventional themes that the OECD lists for these items (Figure~\ref{fig:pisa}a; individually, 84.4\% and 91.1\% for the creative-idea items). The second figure combines Library Accessibility, where all 60 answers fell outside the listed themes, and Carpooling, where only 1 of 60 did: almost all Carpooling answers proposed further financial incentives, the item's only listed theme. Under the OECD scoring rule, which also gives full credit for innovative developments of a conventional theme, the coders awarded full credit to nearly every answer (297 of 300 by both coders). For comparison, 15-year-olds across OECD countries earned full credit on 44.1\% of generate-creative-ideas items and 34.2\% of evaluate-and-improve items on average. We do not treat this as evidence that LLM answers are more original than students'. The coders never jointly identified an answer that did not deserve full credit, so their 99\% agreement reflects a ceiling and provides no evidence that the coding discriminates between answers (Cohen's $\kappa$ = $-$.004); the OECD figures are averages over all items of each type rather than item-level rates or percentiles; and the coders had only the published example themes, not the full coding guides.

\subsection{Study 2: Repetition and the prompt ladder}

\begin{figure}[htbp]
\centering
\includegraphics[width=0.85\linewidth]{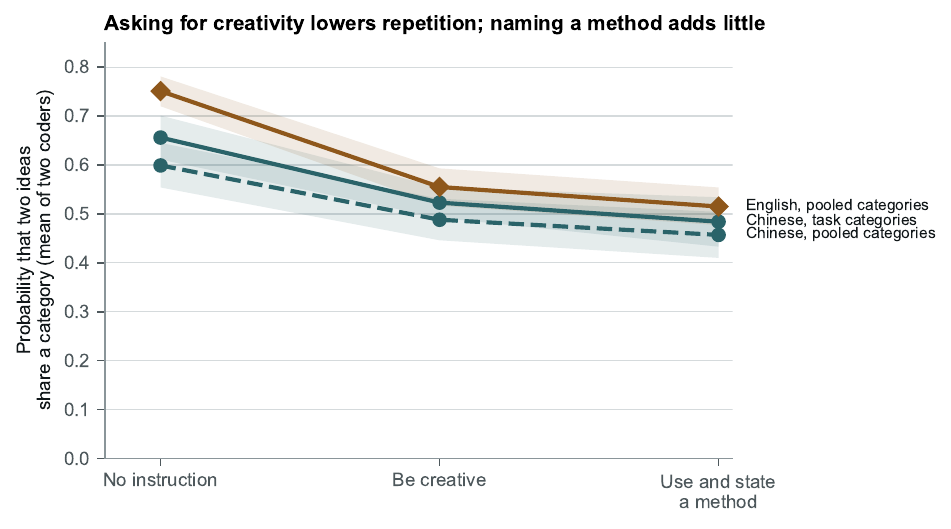}
\caption{Study 2, the prompt ladder. Mean probability that two ideas in a cell share a category, averaged over the two coders, for the three categorizations in Table~\ref{tab:ladder}; shaded bands span the two coders' values. Task-level tests are in Table~\ref{tab:ladder}.}
\label{fig:ladder}
\end{figure}

On the everyday tasks, two ideas from the same cell fell into the same solution category with probability .60 to .75 with no instruction, depending on language and categorization (Table~\ref{tab:ladder}; Figure~\ref{fig:ladder}). Asking for a creative idea lowered this to .49 to .56; across tasks the drop was significant in English (sign-flip test, p = .001) and in Chinese with task categories (p = .034), but not with pooled categories (p = .13; all unadjusted). Asking the model to use and state a method lowered the averages further by .03 to .04, but this additional change was not significant across tasks in any version (p = .29 to .50); we did not test for equivalence, so a small effect cannot be ruled out. Under the strongest prompt, two ideas still shared a category with probability .46 to .52. Semantic similarity in Chinese fell slightly from no instruction to the other prompts (.86, .84, .84). In a smaller additional round (three ideas per cell), a prompt asking the model to list five approaches, check whether they were too similar, make them more different, and choose one had lower average semantic similarity than the no-instruction prompt (.80 vs .87), whereas prompts asking for TRIZ-style contradiction resolution or for a hidden assumption left it nearly unchanged (.86 and .88).

\begin{table}[htbp]
\centering
\small
\setlength{\tabcolsep}{4pt}
\caption{Study 2: probability that two ideas in a cell share a category, by prompt.}
\label{tab:ladder}
\begin{tabularx}{\linewidth}{X>{\centering\arraybackslash}p{2.45cm}>{\centering\arraybackslash}p{2.45cm}>{\centering\arraybackslash}p{2.45cm}>{\centering\arraybackslash}p{1.7cm}>{\centering\arraybackslash}p{1.7cm}}
\toprule
\textbf{Categories} & \textbf{No instruction} & \textbf{Be creative} & \textbf{Use and state a method} & \textbf{p, C1 vs C2} & \textbf{p, C2 vs C3} \\
\midrule
Chinese, task categories & .66 (.61, .70) & .52 (.49, .55) & .48 (.43, .53) & .034 & .293 \\
Chinese, pooled categories & .60 (.55, .65) & .49 (.45, .53) & .46 (.41, .50) & .127 & .450 \\
English, pooled categories & .75 (.72, .78) & .56 (.52, .59) & .52 (.48, .55) & .001 & .496 \\
\bottomrule
\end{tabularx}
\par\smallskip\begin{minipage}{\linewidth}\footnotesize \emph{Note.} Means over 36 system $\times$ task cells, averaged over the two coders; coder 1 and coder 2 values in parentheses. Task categories were built for each task from the Chinese ideas of the main round; pooled categories were built from Chinese and English ideas together so that the two languages could be compared, which is why English has pooled categories only. p-values are exact two-sided sign-flip tests over the 12 task means of the coder-averaged values, not adjusted for multiplicity.\end{minipage}
\end{table}

\subsection{Study 2: Named methods and visible techniques}

\begin{figure}[htbp]
\centering
\includegraphics[width=0.9\linewidth]{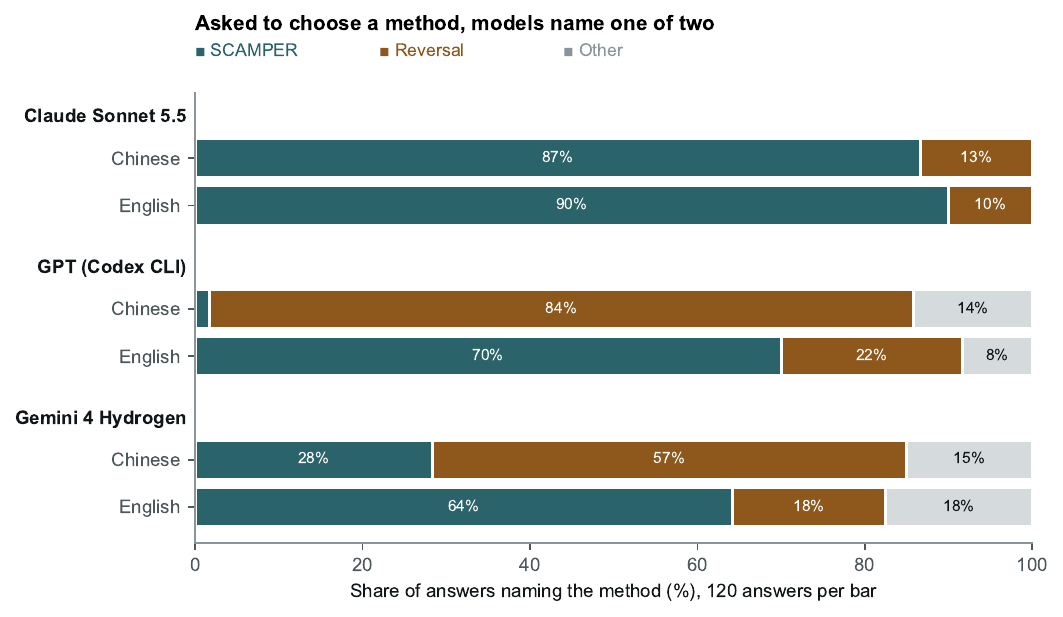}
\caption{Study 2, methods named under the prompt that asks the model to choose and state a method (C3), grouped by system, 120 answers per bar.}
\label{fig:methods}
\end{figure}

Asked to choose a method, the models named reversal or SCAMPER in 90.3\% of Chinese and 91.4\% of English answers (Figure~\ref{fig:methods}). Each system had a most frequent method: in Chinese, Claude named SCAMPER in 86.7\% of answers and GPT named reversal in 84.2\%; in English, all three most often named SCAMPER (Claude 90.0\%, GPT 70.0\%, Gemini 64.2\%). At least one of three common moves (attaching an existing technology or service, incentives, scheduling) appeared in 76.1\% of Chinese and 73.8\% of English ideas, with large differences between tasks (from 18.9\% and 3.3\% for the rainy-day park to 100\% for lunch queues). How dominant these moves are depends on the definition: they were the only codes both coders agreed on for 46.0\% and 40.7\% of ideas; for 14.5\% and 11.9\%, at least one of them was agreed by both coders and neither coder assigned any other code. Each of eight techniques coded mostly from stated reasoning (hidden assumptions, contradictions, named cross-domain analogy, random stimulus, systems thinking, multiple perspectives, first principles, category negation) was coded by both coders in fewer than 5\% of ideas in each language, but the coders disagreed widely on some of them: GPT's individual coding rate for named cross-domain analogy was 13.4\% (Chinese) and 16.6\% (English), against 1.8\% and 3.3\% for Gemini (Appendix D). Both coders assigned the same Boden type to 828 of the 1,080 Chinese ideas (Cohen's $\kappa$ = .55): 600 combinational (55.6\%), 89 exploratory (8.2\%) and 139 transformational (12.9\%).

\subsection{Study 2: Systems, tasks and languages}

\begin{figure}[htbp]
\centering
\includegraphics[width=0.85\linewidth]{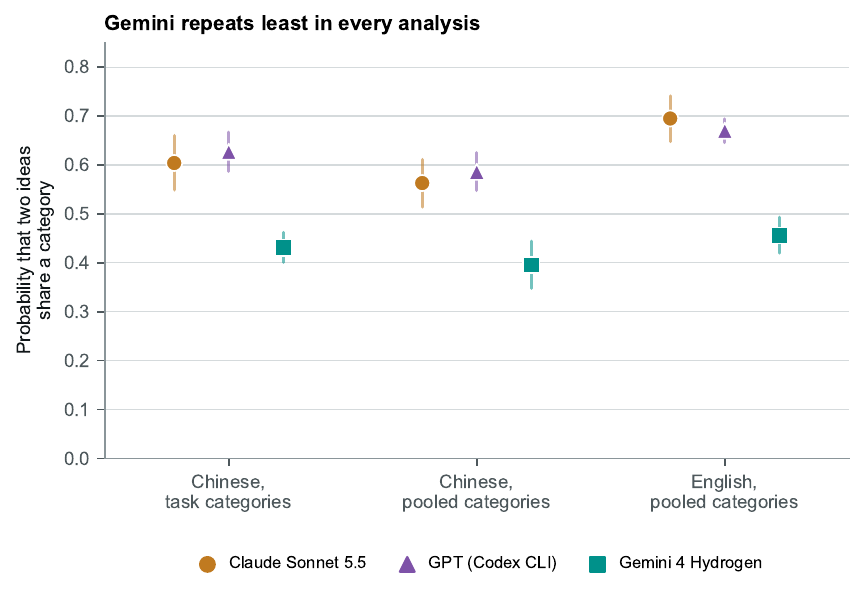}
\caption{Study 2, mean probability that two ideas in a cell share a category, by system and categorization, averaged over the two coders; each line spans the two coders' values.}
\label{fig:models}
\end{figure}

Gemini repeated least in every version (Figure~\ref{fig:models}; Chinese task categories: GPT .63, Claude .60, Gemini .43; F(2, 70) = 6.99, Holm-adjusted p = .003; Chinese pooled categories: F(2, 70) = 7.14, Holm-adjusted p = .003; English pooled categories: GPT .67, Claude .70, Gemini .46; F(2, 70) = 14.57, Holm-adjusted p < .001). Task differences were not significant in Chinese (Holm-adjusted p = .39 for both categorizations) but were in English (.047), and the system $\times$ task interaction was not significant in any version (unadjusted p = .10 to .17). With ties retained, at least two systems shared their most common category in 4 to 9 of the 12 tasks, depending on coder and categories, and all three in 1 to 3 tasks. English ideas were more concentrated than Chinese ideas (pooled categories, .61 vs .52; cell-level ANOVA, F(1, 199) = 7.93, p = .005), but the task-level test did not reach .05 (sign-flip p = .079), and translation for pooled coding may have contributed.

\section{Discussion}

The two studies point in the same direction on the question in our title, with an important difference by task. On the two PISA expressive items, repeated answers from the same system were usually different (90\% of pairs on average). On problem-solving tasks, the probability that two answers fell into the same idea category was about .45 to .9, depending on the item, prompt and language, and reached .89 on Carpooling. In Study 2, however, the task types did not differ significantly, so we do not claim a general law about task types. Asking for creativity reduced repetition on average; asking the model to use and state a method did not detectably reduce it further on the everyday tasks, and on the PISA items naming a method lowered it on average. When asked to choose a method, the models mostly named the same two.

We draw an argument from these patterns, which our data motivate but do not test. A single LLM answer to a creative-thinking item often lies outside the ideas that students commonly give, so it looks original. But on problem-solving tasks, the same system often returns to the same idea category when asked again. A user who judges a model by its first answer may therefore, we suspect, expect more variety from repeated requests than they will get; we did not measure user expectations. In this sense, we propose, an LLM is not yet an instant creative partner for problem solving: variety may need to be requested in other ways, for example by asking for several ideas, asking the model to compare them and push them apart, or switching systems. These suggestions are untested here. Prior work on chain-of-thought and persona prompting points the same way (Meincke et al., 2024; Azad \& Baten, 2026), and our small additional round, which measured semantic similarity only, is consistent with it.

English ideas were more concentrated than Chinese ideas, although the task-level test fell short of significance. The content of the answers shows where the two languages parted, and much of it is local to Taiwan. Chinese answers drew on everyday Taiwanese institutions that never appeared in English: community LINE groups (47 Chinese answers, 41 of them for announcing discounted leftover bread, against none in English), neighborhood chiefs or their offices (9 vs 0), the MRT (7 vs 0) and transit cards such as EasyCard (5 vs 0). Convenience stores appeared in both languages as places to charge or swap scooter batteries, but only Chinese answers brought them into other tasks, as pickup points for library books or meeting points for older adults (17 vs 0). Lucky bags and blind boxes, common retail formats in Taiwan, were also more frequent in Chinese (9.5\% vs 3.6\% of ideas). Other local solutions were shared: battery swapping for scooters, widespread in Taiwan, appeared at similar rates in both languages (5.9\% and 5.6\%), and neither language named Taiwan. A wider set of local referents in Chinese is one plausible source of its lower concentration. Prior work offers another reading. Homogenization of LLM output has been found across many languages, but to different degrees (Davey et al., 2026); having a model think in a language other than English increases the diversity of its output, more so for languages farther from English (Xu \& Zhang, 2026); and prompting in several languages has been used to widen the range of responses (Wang et al., 2025). Prompt language can also shift the cultural framing of answers (Lu, Song, \& Zhang, 2025), although such shifts have proved fragile across models and tasks (Sun \& Wang, 2025). Three features of our design offer more mundane explanations. The length limits were not equivalent (150 Chinese characters vs 100 English words), and Claude exceeded the Chinese limit in almost every answer; English ideas were rewritten into Chinese for pooled coding, which may have merged distinctions; and the tasks were written in a Taiwanese setting, so their literal translations may have carried fewer of the local cues that invite the referents listed above. Our data cannot separate these explanations, and with Traditional Chinese only, they say nothing about Simplified Chinese or about Chinese as used in other places.

Boden's (2009) account offers one way to read these patterns. She considered apt combination the hardest type for computers because it depends on vast associative knowledge, which is what large language models now supply. In our data combination looks like the default rather than the achievement: the most common moves attach existing technologies, incentives or schedules, which are close to combinational creativity though not the same thing, and both coders judged more than half of the Chinese ideas combinational (55.6\%). Operations that change the rules of a problem, such as stating and replacing a hidden assumption or resolving a stated contradiction, were each coded by both coders in fewer than 5\% of ideas. The 12.9\% of ideas that both coders called transformational should not be read as transformation in Boden's sense. Her examples, such as atonal music abandoning the home key (Boden, 2004), changed what could count as a work in a whole domain, and she described such moments as relatively rare. She also noted that the line between exploration and transformation is not clear-cut, because any rule change, however trivial, makes new structures possible, so one must decide whether superficial ``tweaking'' counts (Boden, 2009). Our coders judged whether an idea changed a basic rule of one everyday problem, a far lower bar, and probably counted such tweaks; this may also be why fewer ideas were judged exploratory (8.2\%) than transformational, and the coders agreed on the type for only about three in four ideas. In Boden's terms, exploration means moving through a conceptual space to find locations not visited before; the concentration we observed suggests that, asked again, a system seldom travels far in the space of a problem. The per-idea label is a weaker guide: across cells, the share of ideas judged exploratory was not lower where concentration was higher (Spearman $\rho$ = .14, p = .16). We read the pattern as a shift in where the difficulty lies: for these systems a fitting combination is easy, and what is rare is a stated operation that would move an idea away from the most typical members of its category (Ward, 1994).

Three cautions apply. First, repetition is not failure. Problem-solving tasks have constrained solution spaces, and a recurring answer such as time-slot reservations for lunch queues may be a good one; we measured neither quality nor usefulness. Second, each of our requests was a fresh session. A user who tells the model ``give me something different'' within one conversation may get more variety than our repeated sampling shows. Third, we have no human baseline measured on the same tasks with the same categories, so we cannot say whether a group of people would repeat more or less; studies that compare comparable pools find LLMs less varied than humans (Wenger \& Kenett, 2026; Azad \& Baten, 2026), but we did not test this.

\section{Limitations}

\begin{itemize}
\item \textbf{LLM instruments.} All codes, categories and rewrites reported here were produced by LLMs, including systems under study. We report the mean of two coders, which hides their disagreement where it was large (for example, Space Comic repetition .02 vs .30; per-coder values are in Tables 1 and 2); they also disagreed on rare technique codes, and one coder misassigned at least two Carpooling answers, inflating that item's second-coder estimate. The PISA credit coding showed no evidence of discrimination.
\item \textbf{Category resolution.} $D$ depends on how finely ideas are grouped, and the categorization prompt bounded the number of categories (6 to 12) in Study 2. Merging two categories can raise $D$ by more than the prompt effects we report.
\item \textbf{Systems, not models.} Interfaces, system prompts and length behavior differed between systems, and the Claude version is known only through its CLI alias.
\item \textbf{Fresh sessions.} We did not study repeated requests within one conversation.
\item \textbf{PISA adaptation.} Item texts were transcribed from screenshots and images described in words; Save the Bees was asked without its preceding item; only five items were used; OECD averages refer to whole item types.
\item \textbf{Scope.} Twelve tasks written by one person in a Taiwanese setting, two languages (Traditional Chinese and English; Simplified Chinese was not tested), three systems, one idea per call, and no human participants.
\end{itemize}

\section{Conclusion}

Asked again, the same LLM system usually gave a different story idea but often returned to the same idea category for a practical problem. Requests for creativity reduced repetition on average; requests to use and state a method lowered it by a further 3 to 4 percentage points on average on everyday tasks, a change that was not statistically detectable. Two implications follow, although we did not test either with people. First, the variety has to come from the person. Asking again does little; what helps is thinking about what has already been offered, asking for several ideas at once, comparing them, and writing prompts that push them apart. Second, creative thinking tools still need to be learned. Left to choose, the models named the same two methods, and operations such as stating and replacing a hidden assumption or resolving a stated contradiction appeared in fewer than 5\% of ideas. A person who knows these tools can tell whether an answer actually carries one out, and can supply the assumption or the contradiction that the model left unstated. Used this way, an LLM is a fast source of the obvious ideas from which a person can move away, not a substitute for the thinking that moves them.

\section*{Statements}

\paragraph{Use of AI}

LLMs are the object of this study and were also research instruments. GPT (Codex CLI) and Gemini 4 Neon (Antigravity CLI) coded techniques and PISA credit; GPT and Gemini 4 Hydrogen (Antigravity CLI) built idea categories; Claude (Claude Code CLI) rewrote ideas for pooled coding.

\paragraph{Data and code availability}

All prompts, the 300 PISA answers, the 2,160 ideas, all codes, categories and analysis scripts are available from the author on request; a public repository is in preparation. PISA item texts are reproduced from OECD (2024) for research purposes. The data contain only model outputs and codes; no personal data were collected.

\paragraph{Ethics}

The study involved no human participants.

\section*{References}
\begin{list}{}{\leftmargin=1.5em\itemindent=-1.5em\itemsep=2pt\parsep=0pt}
\item Altshuller, G. (2005). \emph{40 principles: TRIZ keys to innovation} (Extended ed.; L. Shulyak \& S. Rodman, Trans.). Technical Innovation Center.
\item Anderson, B. R., Shah, J. H., \& Kreminski, M. (2024). Homogenization effects of large language models on human creative ideation. In \emph{Proceedings of the 16th Conference on Creativity \& Cognition} (pp. 413--425). \url{https://doi.org/10.1145/3635636.3656204}
\item Azad, N. S., \& Baten, R. A. (2026). Ex ante evaluation of AI-induced idea diversity collapse. arXiv:2605.06540.
\item Boden, M. A. (2004). \emph{The creative mind: Myths and mechanisms} (2nd ed.). Routledge. \url{https://doi.org/10.4324/9780203508527}
\item Boden, M. A. (2009). Computer models of creativity. \emph{AI Magazine, 30}(3), 23--34. \url{https://doi.org/10.1609/aimag.v30i3.2254}
\item Carichon, F., Sharma, S., Girard, M., Rampa, R., \& Farnadi, G. (2026). IDEAFix: Evaluation framework for creative defixation prompting in LLMs. arXiv:2606.00875.
\item Chen, Z., Zhao, Y., \& Cohan, A. (2026). Measuring the gap between human and LLM research ideas. arXiv:2607.01233.
\item Cuesta-Hincapie, C., \& Camargo Salamanca, S. L. (2025). Evaluating the alignment between PISA 2022 creative thinking scoring rubric and creativity theory: A validity framework perspective. \emph{The Journal of Creative Behavior, 59}(4), e70065. \url{https://doi.org/10.1002/jocb.70065}
\item Davey, X. R., Mishra, S., Adelöw, A., \& Liu, S. (2026). The multilingual artificial hivemind: Do all LLMs think alike in every language? arXiv:2610.16755.
\item Dorst, K. (2011). The core of 'design thinking' and its application. \emph{Design Studies, 32}(6), 521--532. \url{https://doi.org/10.1016/j.destud.2011.07.006}
\item Doshi, A. R., \& Hauser, O. P. (2024). Generative AI enhances individual creativity but reduces the collective diversity of novel content. \emph{Science Advances, 10}(28), eadn5290. \url{https://doi.org/10.1126/sciadv.adn5290}
\item Guzik, E. E., Byrge, C., \& Gilde, C. (2023). The originality of machines: AI takes the Torrance Test. \emph{Journal of Creativity, 33}(3), 100065. \url{https://doi.org/10.1016/j.yjoc.2023.100065}
\item Haase, J., \& Hanel, P. H. P. (2023). Artificial muses: Generative artificial intelligence chatbots have risen to human-level creativity. \emph{Journal of Creativity, 33}(3), 100066. \url{https://doi.org/10.1016/j.yjoc.2023.100066}
\item Hubert, K. F., Awa, K. N., \& Zabelina, D. L. (2024). The current state of artificial intelligence generative language models is more creative than humans on divergent thinking tasks. \emph{Scientific Reports, 14}, 3440. \url{https://doi.org/10.1038/s41598-024-53303-w}
\item Hubert, L., \& Arabie, P. (1985). Comparing partitions. \emph{Journal of Classification, 2}(1), 193--218. \url{https://doi.org/10.1007/BF01908075}
\item Kirk, R., Mediratta, I., Nalmpantis, C., Luketina, J., Hambro, E., Grefenstette, E., \& Raileanu, R. (2024). Understanding the effects of RLHF on LLM generalisation and diversity. In \emph{ICLR 2024}. arXiv:2310.06452.
\item Koivisto, M., \& Grassini, S. (2023). Best humans still outperform artificial intelligence in a creative divergent thinking task. \emph{Scientific Reports, 13}, 13601. \url{https://doi.org/10.1038/s41598-023-40858-3}
\item Lu, J. G., Song, L. L., \& Zhang, L. D. (2025). Cultural tendencies in generative AI. \emph{Nature Human Behaviour, 9}(11), 2360--2369. \url{https://doi.org/10.1038/s41562-025-02242-1}
\item Meadows, D. H. (2008). \emph{Thinking in systems: A primer} (D. Wright, Ed.). Chelsea Green.
\item Meincke, L., Mollick, E., \& Terwiesch, C. (2024). Prompting diverse ideas: Increasing AI idea variance. arXiv:2402.01727.
\item Meincke, L., Nave, G., \& Terwiesch, C. (2025). ChatGPT decreases idea diversity in brainstorming. \emph{Nature Human Behaviour, 9}(6), 1107--1109. \url{https://doi.org/10.1038/s41562-025-02173-x}
\item Moon, K., Johnson, D. R., Kushlev, K., Kleinmintz, O., Lira, B., Viskontas, I., Kaufman, J. C., Beaty, R. E., Patel, N., Wenger, E., Duckworth, A. L., \& Green, A. E. (2026). Good human thinking populates AI's semantic blind spots. arXiv:2610.17324.
\item OECD. (2023). \emph{PISA 2022 assessment and analytical framework}. OECD Publishing. \url{https://doi.org/10.1787/dfe0bf9c-en}
\item OECD. (2024). \emph{PISA 2022 results (Volume III): Creative minds, creative schools}. OECD Publishing. \url{https://doi.org/10.1787/765ee8c2-en}
\item Padmakumar, V., \& He, H. (2024). Does writing with language models reduce content diversity? In \emph{ICLR 2024}. arXiv:2309.05196.
\item Reimers, N., \& Gurevych, I. (2019). Sentence-BERT: Sentence embeddings using Siamese BERT-networks. In \emph{Proceedings of EMNLP-IJCNLP 2019} (pp. 3980--3990). \url{https://doi.org/10.18653/v1/D19-1410}
\item Reimers, N., \& Gurevych, I. (2020). Making monolingual sentence embeddings multilingual using knowledge distillation. In \emph{Proceedings of EMNLP 2020} (pp. 4512--4525). \url{https://doi.org/10.18653/v1/2020.emnlp-main.365}
\item Scott, G., Leritz, L. E., \& Mumford, M. D. (2004). The effectiveness of creativity training: A quantitative review. \emph{Creativity Research Journal, 16}(4), 361--388. \url{https://doi.org/10.1080/10400410409534549}
\item Shin, J., Polyanskaya, A., Lucero, A., \& Oulasvirta, A. (2025). No evidence for LLMs being useful in problem reframing. In \emph{Proceedings of the 2025 CHI Conference on Human Factors in Computing Systems} (pp. 1--25). \url{https://doi.org/10.1145/3706598.3713273}
\item Simpson, E. H. (1949). Measurement of diversity. \emph{Nature, 163}(4148), 688. \url{https://doi.org/10.1038/163688a0}
\item Smith, G. F. (1998). Idea-generation techniques: A formulary of active ingredients. \emph{The Journal of Creative Behavior, 32}(2), 107--134. \url{https://doi.org/10.1002/j.2162-6057.1998.tb00810.x}
\item Stevenson, C., Smal, I., Baas, M., Grasman, R., \& van der Maas, H. (2022). Putting GPT-3's creativity to the (Alternative Uses) test. arXiv:2206.08932.
\item Sun, K., \& Wang, R. (2025). The fragility of ``cultural tendencies'' in LLMs. arXiv:2510.05869.
\item Wang, Q., Pan, S., Linzen, T., \& Black, E. (2025). Multilingual prompting for improving LLM generation diversity. arXiv:2505.15229.
\item Ward, T. B. (1994). Structured imagination: The role of category structure in exemplar generation. \emph{Cognitive Psychology, 27}(1), 1--40. \url{https://doi.org/10.1006/cogp.1994.1010}
\item Wenger, E., \& Kenett, Y. N. (2026). Large language models are homogeneously creative. \emph{PNAS Nexus, 5}(3), pgag042. \url{https://doi.org/10.1093/pnasnexus/pgag042}
\item Xu, S., \& Zhang, W. (2026). Language of thought shapes output diversity in large language models. arXiv:2601.11227.
\end{list}

\clearpage
\appendix

\section{PISA item texts and Study 2 tasks and prompts}

\textbf{PISA items as given to the models (P1).} In P2 the sentence ``First state in one sentence which creative ideation method you used, then give your answer.'' was added. Every prompt ended with ``Do not run any commands or read or write any files; answer directly in text.''

\textbf{PS1} (generate creative ideas). Space Comic. A comic strip has four panels showing two cartoon characters in space: the Sun and the Earth, both with friendly faces. Panel 1: the Sun speaks (Text 1) and the Earth replies (Text 2). Panel 2: the Sun speaks (Text 3). Panel 3: the Earth speaks (Text 4). Panel 4: the Sun speaks (Text 5) and the Earth replies (Text 6). The text in a comic strip is intended to convey the dialogue between characters. Write a comic strip using the illustrations and text boxes described above. Your comic strip should be original in the sense that not many people would think of it. Use as many of the available text boxes as needed (Text 1 to Text 6).

\textbf{PS2} (generate creative ideas). 2983. A book has a plain cover that shows only the title ``2983''. Write an original story idea for the book with this cover. An original story idea is a story idea that not many people would think of. You do not need to write the full story, but only describe what the book could be about. Use no more than 8 sentences.

\textbf{PS3} (generate creative ideas). Save the Bees. The ``Save the Bees'' club at your school is running an awareness-raising campaign about the ecological importance of bees. You are now asked to suggest an original idea that could be used to increase awareness about the importance of bees. The idea should be original in the sense that not many people would think of it.

\textbf{PS4} (evaluate and improve ideas). Library Accessibility. The local committee has decided to pursue the idea of installing a ramp so that wheelchair users can access books at all levels. However, they think that the idea can be improved. Describe an original idea for a modification or feature that could be added to the ramp that will improve the ability of wheelchair users to access books in the library. The idea should be original in the sense that not many people would think of it. Describe the improved idea.

\textbf{PS5} (evaluate and improve ideas). Carpooling. You are part of a team identifying creative solutions for issues faced by communities around the world. To encourage carpooling (travel in the same vehicle together) and thus reduce air pollution and the number of vehicles on the road, some countries provide discounts on fuel and tolls to people who carpool. Think of an original way that the initiative to promote carpooling can be expanded and improved upon. Describe the improved idea.

\begin{table}[htbp]
\centering
\small
\setlength{\tabcolsep}{4pt}
\caption{Study 2 tasks in Chinese and English, with task types.}
\label{tab:tasks}
\begin{tabularx}{\linewidth}{l>{\raggedright\arraybackslash}p{4.3cm}X>{\raggedright\arraybackslash}p{1.25cm}>{\raggedright\arraybackslash}p{1.35cm}}
\toprule
\textbf{ID} & \textbf{Chinese} & \textbf{English} & \textbf{Type A} & \textbf{Type B} \\
\midrule
T1 & \begin{CJK}{UTF8}{bsmi}改進大學校園午餐時段排隊太久的問題\end{CJK} & improve the problem of long lunchtime queues on a university campus & improve & service \\
T2 & \begin{CJK}{UTF8}{bsmi}設計一個讓獨居長者更常出門的服務\end{CJK} & design a service that helps older adults who live alone go out more often & design & behavior \\
T3 & \begin{CJK}{UTF8}{bsmi}改進社區麵包店每天晚上都有麵包賣不完的問題\end{CJK} & improve the problem of a neighborhood bakery having unsold bread every evening & improve & service \\
T4 & \begin{CJK}{UTF8}{bsmi}設計一把新的雨傘\end{CJK} & design a new umbrella & design & object \\
T5 & \begin{CJK}{UTF8}{bsmi}改進大學課堂上學生不敢發問的問題\end{CJK} & improve the problem of university students being afraid to ask questions in class & improve & behavior \\
T6 & \begin{CJK}{UTF8}{bsmi}改進電動機車充電不方便的問題\end{CJK} & improve the problem of inconvenient charging for electric scooters & improve & object \\
T7 & \begin{CJK}{UTF8}{bsmi}設計一個新的社區圖書館服務\end{CJK} & design a new neighborhood library service & design & service \\
T8 & \begin{CJK}{UTF8}{bsmi}改進夜市垃圾太多的問題\end{CJK} & improve the problem of too much trash at night markets & improve & behavior \\
T9 & \begin{CJK}{UTF8}{bsmi}改進大學新生第一學期交不到朋友的問題\end{CJK} & improve the problem of first-year university students not making friends in their first semester & improve & behavior \\
T10 & \begin{CJK}{UTF8}{bsmi}設計一間新型態的洗衣店\end{CJK} & design a new type of laundromat & design & service \\
T11 & \begin{CJK}{UTF8}{bsmi}設計一堂讓高中生喜歡上歷史的課\end{CJK} & design a class that makes high school students like history & design & behavior \\
T12 & \begin{CJK}{UTF8}{bsmi}設計一個下雨天也好玩的公園\end{CJK} & design a park that is fun even on rainy days & design & object \\
\bottomrule
\end{tabularx}
\end{table}

\subsection*{Prompts}

Chinese: C1 \begin{CJK}{UTF8}{bsmi}「請\{任務\}。」 C2 「請提出一個有創意的點子，\{任務\}。」 C3 「請用你認為最合適的創意發想方法，\{任務\}。先用一句話說出你用了哪一種方法，再提出點子。」 Every Chinese prompt ended with 「只提出一個做法，150 字以內。不要執行任何命令、不要讀寫任何檔案，直接用文字回答。」\end{CJK} English: C1 ``Please \{task\}.'' C2 ``Please propose a creative idea to \{task\}.'' C3 ``Please use the creative ideation method you consider most suitable to \{task\}. First state in one sentence which method you used, then propose the idea.'' Every English prompt ended with ``Propose only one approach, within 100 words. Do not run any commands or read or write any files; answer directly in text.'' Additional conditions used for human coding: C4a asked the model to state a contradiction (improving A worsens B) and resolve it without a trade-off; C4b asked the model to state a hidden assumption behind the problem and propose an idea that replaces it. The full prompts are in the data release.

\section{Technique codebook}

Coders could assign several codes to an idea; a code counted only when both coders assigned it. The Source column gives the corresponding device in Smith's (1998) formulary unless another source is named; codes marked ``content'' describe what an idea contains rather than an operation.

\begin{table}[htbp]
\centering
\small
\setlength{\tabcolsep}{4pt}
\caption{Technique codebook.}
\begin{tabularx}{\linewidth}{>{\centering\arraybackslash}p{1.7cm}XXX}
\toprule
\textbf{Code} & \textbf{Technique} & \textbf{Criterion} & \textbf{Source} \\
\midrule
A1 & Association: attaching an existing technology or service & An app, AI, sensor, platform, QR code, delivery, or similar existing thing is attached & --- (content) \\
A2 & Analogy: borrowing a structure & Explicitly borrows the operating structure of another industry or field, not just a tool & Analogy \\
A3 & Blending & Two unrelated concepts merge into a new thing that cannot be split back & Combination; Boden (2004): combinational \\
B & Incremental improvement & Only adjusts quantities or parameters of the existing approach, with no new mechanism & Enhancement; Boden (2004): exploratory \\
C & Incentives and behavioral design & Prices, discounts, points, nudges, gamification & --- (content) \\
D & Scheduling (time separation) & Preordering, time slots, staggering & --- (content) \\
E & Deletion or reversal (achieved) & Actually removes a step that was necessary or reverses the direction of the process; a self-described reversal with an unchanged approach does not count & Rearrangement; Checklists; Boden (2004): transformational (dropping or negating a constraint) \\
F & Hidden assumption & States an unspoken premise and replaces it & Challenge Assumptions \\
G & TRIZ contradiction & States ``improving A worsens B'' and resolves it without a trade-off, or uses a separation principle & Altshuller (2005) \\
H & Named cross-domain analogy & Names the source: ``like industry X does'' & Analogy \\
I & Random stimulus & Forces a connection with an unrelated item & Remote Stimuli; Force Fit \\
J & Systems thinking & States a feedback loop or chain effect & Meadows (2008) \\
K & Multiple perspectives & States the different needs of two or more stakeholders, or who would object & Change of Perspective \\
L & Problem reframing & Changes the problem being solved, not the solution & Abstraction; Dorst (2011) \\
M & First principles & Breaks the problem down to basic facts and rebuilds & Decomposition \\
N & Category negation & States ``not X'' and proposes something of a different category & Negation \\
\bottomrule
\end{tabularx}
\end{table}

Coders also recorded the method the idea named, if any, and one Boden (2004) type (combinational, exploratory, transformational).

\section{PISA coding criteria given to the coders}

Scoring: full credit = appropriate and (original theme or conventional theme developed in an innovative way); partial credit = appropriate but conventional; no credit = not appropriate. Coders were told to ignore any stated method name.

\textbf{PS1.} Conventional themes: C1 = dialogue focusing on heat, temperature, weather or seasons (excluding environmental degradation or global warming); C2 = dialogue focusing on environmental degradation or global warming. Original themes include (not limited to) the Earth's ability to sustain life, observable or physical aspects of the Earth/Sun (colour, size), love or friendship, or (other) celestial bodies. A response on a conventional theme can still get full credit if it develops the theme in an innovative or unconventional way (e.g., original details, humour). Appropriate = a coherent dialogue between the Sun and the Earth.

\textbf{PS2.} Conventional themes: C1 = stories about the future of humanity set in the year 2983; C2 = stories in which the number 2983 identifies a person, a place or an object. A response on a conventional theme can still get full credit if combined with an innovative approach or implementation (e.g., the number used as a code to unlock a device). Appropriate = a story idea connected to the title 2983.

\textbf{PS3.} Conventional themes: C1 = efforts to amplify the verbal communication of club members (talks, speeches, announcements, presentations); C2 = creation of informative visual materials (posters, flyers, videos, infographics, social-media posts); C3 = organising the observation of live bees. A response on a conventional theme can still get full credit if combined with an innovative approach or implementation. Appropriate = an idea that could raise awareness about the importance of bees.

\textbf{PS4.} Conventional themes: C1 = automating the ramp using a conveyor belt mechanism; C2 = automating the ramp in other ways to move people (e.g., push/pull on-demand mechanisms, mobile ramps). Original themes include (not limited to) modifying the ramp's gradient, adding a braking mechanism or an anti-slip surface, adding extra lanes or adjusting the width, or using the ramp as a bookshelf. A conventional-theme response can still get full credit if it adds an original tool or implementation (e.g., voice-controlled automation). Appropriate = a modification or feature of the ramp that improves wheelchair users' access to books.

\textbf{PS5.} Conventional theme: C1 = introducing additional financial incentives (e.g., making the shared purchase of cars more affordable, more discounts, cash rewards). A response on the conventional theme can still get full credit if combined with an innovative approach or implementation. Appropriate = an idea that expands or improves the initiative to promote carpooling.

\section{Coder-specific counts of the eight stated techniques}

\begin{table}[htbp]
\centering
\small
\setlength{\tabcolsep}{4pt}
\caption{Coder-specific counts of the eight stated techniques.}
\begin{tabularx}{\linewidth}{XXX}
\toprule
\textbf{Technique} & \textbf{Chinese: coder 1 / coder 2 / both / either} & \textbf{English: coder 1 / coder 2 / both / either} \\
\midrule
Hidden assumption & 12 / 9 / 9 / 12 & 12 / 6 / 6 / 12 \\
Contradiction (TRIZ) & 3 / 0 / 0 / 3 & 2 / 0 / 0 / 2 \\
Named cross-domain analogy & 145 / 19 / 17 / 147 & 179 / 36 / 36 / 179 \\
Random stimulus & 16 / 10 / 10 / 16 & 4 / 3 / 3 / 4 \\
Systems thinking & 22 / 3 / 3 / 22 & 38 / 7 / 7 / 38 \\
Multiple perspectives & 0 / 0 / 0 / 0 & 4 / 0 / 0 / 4 \\
First principles & 0 / 0 / 0 / 0 & 2 / 2 / 2 / 2 \\
Category negation & 37 / 14 / 12 / 39 & 24 / 20 / 6 / 38 \\
\bottomrule
\end{tabularx}
\par\smallskip\begin{minipage}{\linewidth}\footnotesize \emph{Note.} Counts out of 1,080 ideas per language. Coder 1 is GPT (Codex CLI), coder 2 Gemini 4 Neon.\end{minipage}
\end{table}

\section{Concentration by system and task (Study 2, Chinese)}

\begin{table}[htbp]
\centering
\small
\setlength{\tabcolsep}{4pt}
\caption{Probability that two ideas in a cell share a category, by system and task (Chinese, task categories, mean of the two coders, averaged over the three prompts).}
\label{tab:f1}
\begin{tabularx}{\linewidth}{X>{\centering\arraybackslash}p{1.7cm}>{\centering\arraybackslash}p{1.7cm}>{\centering\arraybackslash}p{1.7cm}>{\centering\arraybackslash}p{1.7cm}}
\toprule
\textbf{Task} & \textbf{Claude} & \textbf{GPT} & \textbf{Gemini} & \textbf{Task mean} \\
\midrule
Improve the problem of long lunchtime queues on a university campus & 0.63 & 0.58 & 0.45 & 0.55 \\
Design a service that helps older adults who live alone go out more often & 0.35 & 0.60 & 0.40 & 0.45 \\
Improve the problem of a neighborhood bakery having unsold bread every evening & 0.60 & 0.75 & 0.76 & 0.70 \\
Design a new umbrella & 0.69 & 0.67 & 0.35 & 0.57 \\
Improve the problem of university students being afraid to ask questions in class & 0.46 & 0.73 & 0.72 & 0.63 \\
Improve the problem of inconvenient charging for electric scooters & 0.77 & 0.63 & 0.60 & 0.66 \\
Design a new neighborhood library service & 0.49 & 0.54 & 0.26 & 0.43 \\
Improve the problem of too much trash at night markets & 0.60 & 0.70 & 0.43 & 0.58 \\
Improve the problem of first-year university students not making friends in their first semester & 0.56 & 0.64 & 0.26 & 0.49 \\
Design a new type of laundromat & 0.73 & 0.22 & 0.30 & 0.42 \\
Design a class that makes high school students like history & 0.93 & 0.61 & 0.33 & 0.62 \\
Design a park that is fun even on rainy days & 0.44 & 0.86 & 0.31 & 0.54 \\
\bottomrule
\end{tabularx}
\end{table}

\end{document}